\documentclass[showkeys,
 reprint,
 amsmath,amssymb,
 aps,
pra,
]{revtex4-2}

\usepackage[utf8]{inputenc}
\usepackage{newunicodechar}
\newunicodechar{ }{ }  

\usepackage{booktabs}

\usepackage{array}
\usepackage{multirow}
\usepackage{rotating}
\usepackage{hyperref}
\usepackage{longtable}
\usepackage{graphicx}
\usepackage{dcolumn}
\usepackage{bm}

\usepackage{xcolor}

\begin{document}

\preprint{APS/123-QED}

\title{RARE: A Reference-Anchored Ranking Estimator for Large-Scale Relativistic Configuration-Interaction Calculations}

\author{Yongjian Jia$^1$}
\author{Yanlan Xu$^1$}
\author{Maijuan Li$^{1,2,3}$}
\author{Yulong Ma$^{1,2,3}$}
\author{Chenzhong Dong$^{1,2,3}$}
\author{Xiaobin Ding$^{1,2,3}$}
\email{dingxb@nwnu.edu.cn}

\affiliation{$^{1}$ Key Laboratory of Atomic and Molecular Physics and Functional Materials of Gansu Province, College of Physics and Electronic Engineering, Northwest Normal University, Lanzhou 730070, China}

\affiliation{$^{2}$ Gansu International Scientific and Technological Cooperation Base of Laser Plasma Spectroscopy, Lanzhou 730070, China}

\affiliation{$^{3}$ Gansu Provincial Research Center for Basic Disciplines of Quantum Physics, Lanzhou 730070, China}

\date{\today}

\begin{abstract}
Large-scale relativistic configuration-interaction (CI)
calculations are bottlenecked by the rapid growth of configuration state functions (CSFs).
We develop a Reference-Anchored Ranking Estimator (RARE) that enables neural-network-guided CSF selection across multiple $J$ blocks, including $J=0$.
Individual-descriptor benchmarks for the ground-state energy of Re I reveal the
particular effectiveness of the orbital-resolved occupation changes relative to the reference CSF. 
Re I benchmarks also demonstrate improved run-to-run reproducibility compared
with the conventional CNN approach, the standard deviation and the mean of the energy deviations are reduced by approximately 84\% and 43\%, respectively.
For the energy levels of Pr$^{9+}$, a direct joint benchmark for the $J=0$ and $J=1$ blocks shows that the first RARE-guided expansion yields eigenenergy deviations of 0.17 and 0.25~meV, respectively, relative to the complete SDT-RCI results, both within the 0.5~meV convergence criterion.
Final pruning retains 13.9\% of the joint $J=0,1$ CSF space while preserving the excitation energy.
For the million-CSFs $J=2,3,4$ spaces, RARE reduces the final CSF expansions to
approximately 10\% of their original sizes; the resulting Dirac--Coulomb eigenenergies change by only 0.01--0.02~meV after final pruning, and the calculated excitation energies
deviate from experiment by 0.57\%--0.90\%.

\end{abstract}

\maketitle

\section{Introduction}

Accurate relativistic atomic data are essential for interpreting complex atomic spectra, modeling plasmas, and investigating the properties of highly charged ions. Such data include energy levels, transition wavelengths, radiative transition probabilities, and other related atomic parameters. They underpin a wide range of applications, including spectroscopic analysis, plasma modeling, and tests of relativistic and quantum electrodynamic effects \cite{Gumberidze2005,Si2017,Safronova2018,Kozlov2018,Ding2020,Silwal2025}. For example, the interpretation and simulation of spectra emitted by high-$Z$ impurity ions in magnetic confinement fusion devices rely on accurate atomic structure data \cite{Puetterich2010}. Collisional-radiative (CR) models use these data to interpret plasma spectra and diagnose important plasma parameters, including electron temperature and electron density, while also supporting investigations of impurity transport \cite{Ding2021,Summers2006,Li2026}. Beyond their applications in plasma physics, precise energy levels and transition properties of highly charged ions and superheavy atom provide valuable opportunities to investigate electron correlation effects \cite{Micke2020,King2022,Wu2025,Lou2026}, the Breit interaction, and quantum electrodynamic (QED) corrections \cite{Liu2022,Wu2025b}, particularly in medium- and high-$Z$ atomic systems \cite{Wu2025a}.

In configuration interaction (CI) theory \cite{GRANT199459}, an atomic state function (ASF), $|\Psi\rangle$, is expressed as a linear combination of configuration state functions (CSFs), $|\Phi_\alpha\rangle$:
\begin{equation}
	|\Psi\rangle = \sum_\alpha c_\alpha |\Phi_\alpha\rangle,
\end{equation}
where $c_\alpha$ denotes the expansion coefficient of the $\alpha$-th CSF. The corresponding energy levels and wave functions are obtained by solving the eigenvalue problem of the Hamiltonian matrix. Although the CI formalism is well established, its practical application to complex atomic systems faces a major computational challenge: the rapid growth of the CSF basis as the configuration space is expanded. This problem becomes particularly severe in relativistic atomic structure calculations of heavy and open-shell systems, where a large number of CSFs is required to account for electron correlation and achieve high accuracy \cite{Fischer2016,Joensson2023}. The active-space approach, widely employed in multi-configuration Dirac--Hartree--Fock (MCDHF)/CI calculations, systematically expands the orbital and configuration spaces to improve the description of electron correlation \cite{UrquizaGonzalez2026,Wu2026}. However, the resulting increase in the number of CSFs leads to a substantial rise in computational cost, particularly in the construction and diagonalization of large Hamiltonian matrices \cite{Bilous2024PRA,Cheung2021}. Consequently, even with state-of-the-art high-performance computing facilities, high-precision calculations remain computationally prohibitive for many complex atomic systems \cite{Bilous2023PRL}. Efficiently identifying and retaining the most important CSFs while controlling the computational cost is therefore a central challenge in large-scale relativistic atomic structure calculations.

Machine learning has recently emerged as a promising approach to alleviating the computational bottleneck in large-scale CI calculations. In quantum chemistry, machine-learning configuration interaction methods employ neural networks trained on previously evaluated configurations to rank unevaluated candidates in selected-CI expansions \cite{Coe2018}, and have subsequently been extended to calculations of both ground and excited states \cite{Casier2026}. Other neural-network-based approaches, including neural-network quantum states \cite{Carleo2017}, FermiNet \cite{Pfau2020}, PauliNet \cite{Hermann2020}, and their transformer-based extensions \cite{Shang2025}, take a different route by representing the many-electron wave function directly, achieving high accuracy for atoms and molecules, including their low-lying excited states \cite{Entwistle2023}. Machine learning has also found applications in atomic physics, ranging from Hartree--Fock-level calculations of lanthanide atoms \cite{Ma2024} to the prediction of transition probabilities \cite{Michalenko2021}, atomic spectral parameters such as transition wavelengths and oscillator strengths \cite{Liu2026}, and term analysis of dense open-shell spectra \cite{Ding2026}.

More directly related to the present work, Bilous et al. \cite{Bilous2023PRL} introduced a deep-learning-assisted approach to reducing the computational cost of relativistic atomic structure calculations. Rather than performing a single CI calculation in the full configuration space, their method constructs a sequence of CI expansions over progressively enlarged subsets of CSFs. At each iteration, a neural-network classifier is trained using the expansion coefficients obtained from the preceding CI calculation to predict the importance of unevaluated CSFs. The selection threshold is progressively adjusted until the calculated energy converges. Implemented within the GRASP2018 package \cite{FroeseFischer2019}, this approach was demonstrated for the ground states of Re and Os. Subsequently, the framework was extended within the pCI package \cite{Cheung2021}, employing dense neural networks and compressed representations of relativistic configurations to reduce the computational overhead associated with neural-network inference. The extended method also enabled simultaneous CSF selection for multiple atomic levels and was applied to calculations of the energy levels of Fe$^{16+}$ and Ni$^{12+}$ \cite{Bilous2024PRA}. These developments demonstrate the potential of neural-network-assisted CSF selection for large-scale atomic structure calculations. Nevertheless, the applicability of the original scheme within the MCDHF framework implemented in GRASP2018 remains limited for certain angular-momentum states. In particular, our tests indicate that the scheme cannot be applied to calculations of $J=0$ states, highlighting the need for a more general and physically informed configuration-selection strategy.

In this work, we propose a Reference-Anchored Ranking Estimator (RARE), a physically guided extension of the neural-network-assisted CI framework. The central idea is to incorporate dominant reference CSFs selected from an initial CI calculation into the feature representation, thereby characterizing candidate configurations relative to physically important reference configurations rather than relying solely on their individual configuration representations. Specifically, RARE introduces four additional physical descriptors: one single-electron orbital-energy descriptor and three reference-relative descriptors characterizing excitation patterns, changes in orbital occupation numbers, and orbital-energy differences with respect to the reference CSFs. By incorporating these physically motivated features into the neural-network model, RARE aims to improve the identification of important CSFs and enhance the consistency of configuration ranking across different angular-momentum blocks.

We implement RARE in the GRASP2018 relativistic atomic structure package \cite{FroeseFischer2019} and assess its performance through two benchmark systems. First, calculations for neutral rhenium (Re I) are used to evaluate the robustness of RARE relative to the existing CNN-based method. Second, we apply RARE to the calculation of multiple transition energies in $\mathrm{Pr}^{9+}$ to examine its capability to predict and select important CSFs across different angular-momentum states. The accuracy of the resulting CI expansions is assessed by comparison with high-accuracy SDT-RCI reference results for the $J=0$ and $J=1$ states. We also investigate the computational efficiency and resource requirements of the method, providing an assessment of its potential for large-scale relativistic atomic structure calculations.

The remainder of this article is organized as follows. Section \ref{sec:theory} describes the MCDHF/RCI theoretical framework, the RARE neural-network architecture, and the iterative configuration-selection procedure. Section \ref{sec:results} presents the computational results for Re I and $\mathrm{Pr}^{9+}$, including an examination of the contributions of the extended physical features, the configuration-selection strategies, and model robustness to the convergence behavior. Finally, Section \ref{sec:conclusion} summarizes the main findings and discusses prospects for neural-network-assisted large-scale relativistic atomic calculations.

\section{Theory} \label{sec:theory}

\subsection{Multi-configuration Dirac--Hartree--Fock method}

The calculations in this work are performed within the multi-configuration Dirac--Hartree--Fock (MCDHF) method, followed by relativistic configuration interaction (RCI) calculations \cite{GRANT199459}.

For an $N$-electron atomic system, the Dirac--Coulomb Hamiltonian in atomic units is given by
\begin{equation}
	H_{DC} = \sum_{i=1}^N \left( c\boldsymbol{\alpha}_i \cdot \mathbf{p}_i + (\beta_i - 1)c^2 - \frac{Z}{r_i} \right) + \sum_{i<j}^N \frac{1}{r_{ij}},
	\label{eq:dc_hamiltonian}
\end{equation}
where $c$ is the speed of light, $\boldsymbol{\alpha}_i$ and $\beta_i$ are the Dirac matrices, $\mathbf{p}_i$ is the momentum operator, and $Z$ is the nuclear charge. The second term represents the electron--electron Coulomb interaction.

Within the MCDHF framework, the atomic state function (ASF) is represented by a linear combination of configuration state functions (CSFs) having the same parity $P$, total angular momentum $J$, and its projection $M_J$:
\begin{equation}
	\Psi(\gamma P J M_J) = \sum_{i=1}^{N_{\text{CSF}}} c_i \Phi_i(\gamma_i P J M_J),
	\label{eq:csf_wf_expansion}
\end{equation}
where $N_{\text{CSF}}$ denotes the dimension of the CSF basis, $c_i$ is the mixing coefficient of the $i$th CSF, and $\gamma_i$ represents the additional quantum numbers required to uniquely specify that CSF, including the orbital occupation numbers and intermediate angular-momentum coupling quantum numbers.

In the MCDHF procedure, the total energy is minimized variationally with respect to both the radial orbitals and the CSF mixing coefficients within a restricted CSF space. The optimized radial orbitals are then kept fixed, and the CI eigenvalue problem is solved in an extended CSF space without further orbital optimization \cite{Joensson2023}:
\begin{equation}
	\sum_j H_{ij} c_j = E c_i,
\end{equation}
where $H_{ij} = \langle \Phi_i | \hat{H} | \Phi_j \rangle$ is the Hamiltonian matrix element between the $i$th and $j$th CSFs. Since all CSFs are constructed from the same orthonormal set of Dirac orbitals, they are mutually orthonormal, such that $S_{ij} = \delta_{ij}$, and the generalized eigenvalue problem reduces to the standard eigenvalue problem above. Furthermore, because the radial orbitals remain unchanged when the CSF basis is varied, the Hamiltonian matrix associated with any selected CSF subspace is a principal submatrix of the Hamiltonian matrix in the full CSF space.

In the subsequent RCI calculations, the radial orbitals are kept fixed, while additional relativistic and QED contributions are included in the Hamiltonian. These contributions include the frequency-independent Breit interaction and QED corrections, such as the self-energy (SE) and vacuum polarization (VP). The resulting Hamiltonian is then diagonalized to obtain the corresponding energy levels and mixing coefficients.

\subsection{Workflow of the Reference-Anchored Ranking Estimator}

\begin{figure}[htbp]
	\centering
	\includegraphics[width=0.5\textwidth]{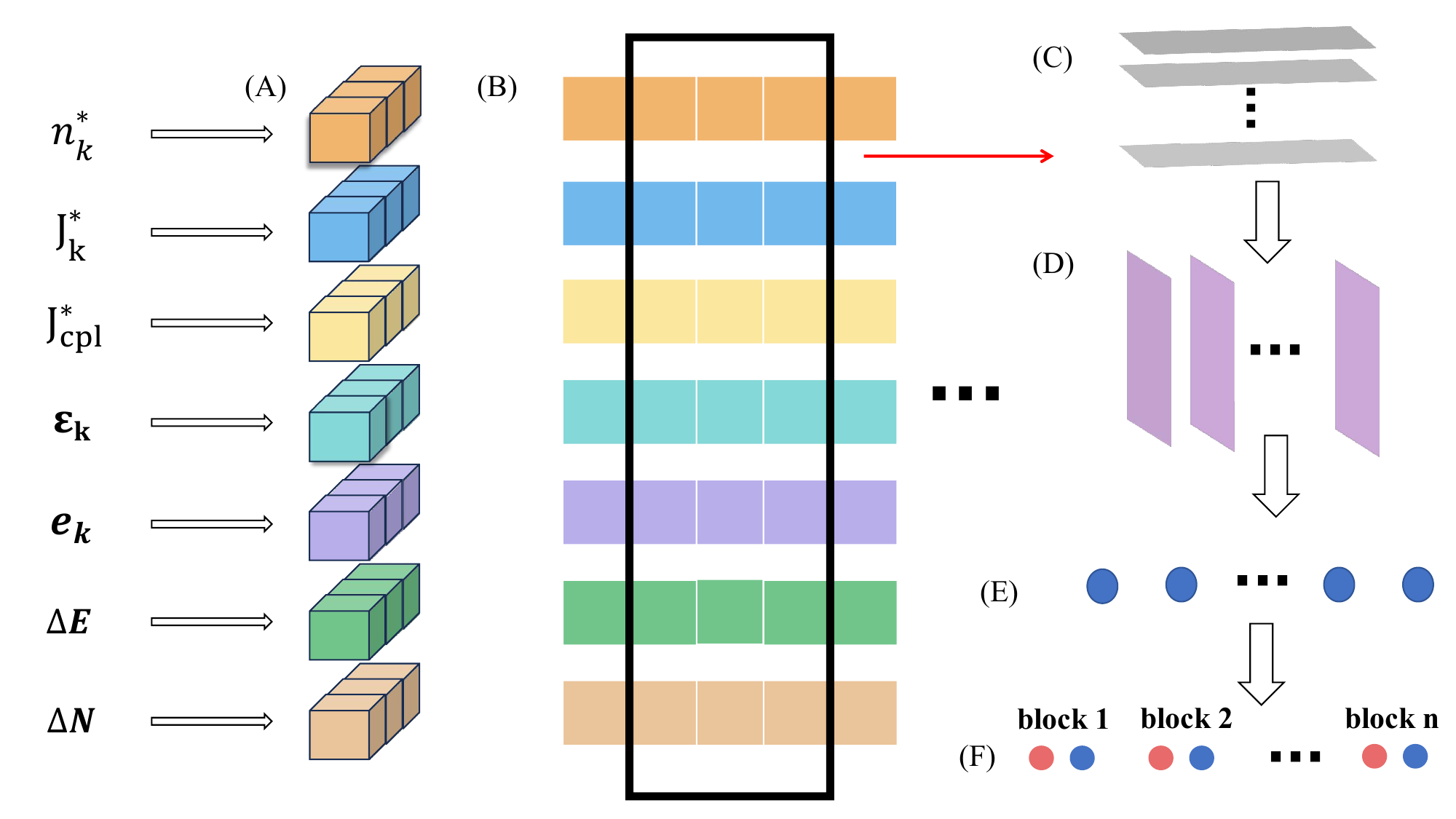}
	\caption{Architecture of the RARE neural network. The model takes an $N_{\mathrm{CSF}}\times N_{\mathrm{orb}}\times 7$ physical feature tensor as input (A), i.e., one $N_{\mathrm{orb}}\times 7$ matrix per CSF. 
		The first convolutional module consists of a one-dimensional Conv1D layer with 96 filters and a kernel size of 3 (B).
		The second convolutional module consists of a one-dimensional Conv1D layer with 16 filters and a kernel size of 1 (C).
		Layer normalization and flattening are performed subsequently, preserving the orbital ordering in place of global average pooling, so that the orbital-ordered representation is retained before the fully connected layers (D).
		The extracted features are then fed into fully connected feature-mapping layers with 150, 120, and 90 neurons, respectively (E).
		A shared binary Softmax output layer serves as the classifier for CSF importance ranking; the same classifier is shared across different $J$ blocks (F).
	}  
	\label{Fig 1}
\end{figure}

The architecture of the proposed neural network is illustrated in Fig.~\ref{Fig 1}. Each CSF is represented by seven numerical descriptors for each relativistic subshell, which are divided into two groups.

The first three descriptors characterize the intrinsic properties of a CSF. For orbital $k$, the fractional occupation number $n^*_k$ and the subshell angular momentum $J_k$ describe the electronic configuration within subshell $k$. The intermediate coupling angular momentum $J_{\mathrm{cpl}}$ is obtained through the successive coupling of the subshell angular momenta along the coupling chain.

Let \(N_k\) denote the occupation number of subshell \(k\), \(g_k=2j_k+1\) its capacity, and \(n^*_k=N_k/g_k\) its fractional occupation. For each \((J,\pi)\) block, a reference CSF is selected from the initial CI calculation performed in a relatively small CSF space. Specifically, the CSF with the largest absolute mixing coefficient, \(|c_i|\), is chosen as the reference. Relative to this reference CSF, whose occupation numbers are denoted by \(N_k^{\mathrm{ref}}\), four additional descriptors are introduced: the orbital binding energy \(\varepsilon_k\), the absolute change in fractional occupation \(e_k=|n^*_k-n_k^{* \mathrm{ref}}|\), the excitation order
\(\Delta N=\frac{1}{2}\sum_k|N_k-N_k^{\mathrm{ref}}|\), and the summed orbital-binding-energy change
\(\Delta E=\sum_k\varepsilon_k(N_k-N_k^{\mathrm{ref}})\).

The orbital binding energies are first log-scaled and $min - max$ normalized over the subshells of the basis. The excitation order \(\Delta N\) is normalized by its maximum value within each \((J,\pi)\) block. Similarly, \(\Delta E\) is transformed as
$\log_{10}{(1+|\Delta E|)}$ and then normalized by the maximum absolute value of the transformed quantity within the corresponding block. With the convention that \(\varepsilon_k\) denotes a positive binding energy, \(\Delta E\) is negative for a pure excitation. The seven input channels are summarized in Table~\ref{tab:features}.

The physical motivation for this grouping comes from the first-order estimate
\(c_i\simeq H_{iR}/(E_R-E_i)\), which is used here as a qualitative guide rather than as an exact expression for the multi-electron mixing coefficient. In first-order perturbation theory, the mixing coefficient of a candidate CSF depends on its Hamiltonian coupling to the reference CSF and the corresponding energy separation. The summed orbital-binding-energy change provides an approximate estimate of this energy separation, while the occupation-change pattern and excitation order characterize the structure of the excitation. For a Hamiltonian containing at most two-body operators, CSFs with \(\Delta N>2\) do not couple directly to the reference CSF and can contribute only through higher-order configuration mixing. These descriptors therefore provide physically motivated inputs for learning CSF importance. Among the four additional descriptors, \(\varepsilon_k\) is an intrinsic orbital quantity independent of the reference CSF, whereas \(e_k\), \(\Delta N\), and \(\Delta E\) are reference-relative quantities.

As illustrated in Fig.~\ref{Fig 1}(B) and Fig.~\ref{Fig 1}(C), the input tensor is first processed by a one-dimensional convolutional layer with 96 filters and a kernel size of 3, followed by a second one-dimensional convolutional layer with 16 filters and a kernel size of 1. These layers perform feature extraction along the ordered subshell dimension. Both convolutional layers use the rectified linear unit (ReLU) activation function. Unlike the approach of Bilous \emph{et al.}~\cite{Bilous2023PRL}, zero padding is applied in the convolutional operations to preserve the original orbital dimension.

In the work of Bilous \emph{et al.}~\cite{Bilous2023PRL}, the angular-momentum channels are normalized by the total angular momentum of the level, using $(J_k/J)$ and $(J_{\mathrm{cpl}}/J)$. For a $J=0$ level, this normalization is undefined, so these channels cannot be used directly for training the network. This limitation arises from the normalization scheme rather than from the $J=0$ state itself, whose CSFs possess well-defined subshell and intermediate coupling angular momenta. Moreover, this normalization maps the final coupling angular momentum of every block to unity, thereby removing information about the total angular momentum that could otherwise distinguish different $J$ blocks.

As illustrated in Fig.~\ref{Fig 1}(D), each CSF is represented by an $N_{\mathrm{orb}}\times 7$ matrix, where the seven descriptors serve as input channels along the subshell dimension. The network input is therefore an $N_{\mathrm{CSF}}\times N_{\mathrm{orb}}\times 7$ tensor, where $N_{\mathrm{orb}}$ is the number of relativistic subshells. Each subshell position $k$ corresponds to a fixed $(n,l,j)$ subshell, and the ordering of these positions is identical across all $(J,\pi)$ blocks. Consequently, $l_k$ is determined by the subshell index.

Parity is not included as an input channel because all CSFs within a given $(J,\pi)$ block have the same parity, making such a channel constant within that block. If a single model is trained jointly on blocks of different parities, the parity can in principle be inferred from the occupation pattern through
$P=(-1)^{\sum_k N_k l_k}$, where $N_k$ is the integer occupation number of subshell $k$; the fractional occupation $n_k$ is provided as the corresponding network input. A joint test involving both even- and odd-parity blocks is left for future work.

As illustrated in Fig.~\ref{Fig 1}(E), the convolutional features are subsequently processed by layer normalization (LayerNorm) and flattening operations, and are then passed to fully connected layers containing 150, 120, and 90 neurons, respectively. As shown in Fig.~\ref{Fig 1}(F), a two-class Softmax output layer produces the predicted probabilities for the ``important'' and ``unimportant'' categories. The predicted importance scores are used to rank candidate CSFs and guide the subsequent expansion of the CI space. The same classifier parameters are shared across the $J$ blocks included in a given training run. At each iteration, the network is reinitialized and retrained using the updated CSF labels.

Training is performed using the Adam optimizer with a learning rate of $10^{-3}$, categorical cross-entropy as the loss function, a batch size of 32, and a maximum of 100 epochs. At each outer iteration, the CSFs generated across all active \((J,\pi)\) blocks are pooled to form a single training set. The pooled dataset is then shuffled using a fixed random seed, with the final 20\% reserved for validation. This split is performed once on the entire pooled dataset rather than independently within each block. Neither block-wise nor class-wise stratification is applied, and no per-block reweighting is used. Consequently, blocks containing more computed CSFs contribute proportionally more samples to the training process. Because the initial random samples differ between independent trials, the resulting validation sets are not necessarily identical across trials, despite the use of the same random seed and the same 80/20 splitting procedure. Early stopping is based exclusively on the area under the receiver operating characteristic curve (AUC) evaluated on the validation set. Accuracy, precision, and recall are monitored only to track training performance; they are not used as early-stopping criteria or to select the model weights. A patience of 8 epochs is used, after which the model parameters are restored to those corresponding to the best validation AUC.

The network is trained using categorical cross-entropy without class reweighting. Candidate CSFs are ranked according to their predicted importance scores, and a prescribed fraction of the highest-ranked candidates is retained for the next CI calculation. The source code and user manual for RARE are publicly available at Ref.~\cite{RAREcode}. The entire network framework is implemented using the TensorFlow/Keras platform \cite{3026877.3026899}.

\begin{table}[htb]
	\centering
	\small
	\setlength{\tabcolsep}{8pt}
	\caption{Seven input channels of RARE. \(N_k\) is the occupation number of subshell \(k\), \(g_k=2j_k+1\) is its capacity (e.g., \(g_k=2\) for \(p_{1/2}\) and \(4\) for \(p_{3/2}\)), and \(n_k=N_k/g_k\) is its fractional occupation. Channels 5--7 are reference-relative. For each \((J,\pi)\) block, the reference is selected as the CSF with the largest absolute mixing coefficient in the initial CI calculation performed in a relatively small CSF space. Channels 1--3 are obtained from the CSF list, while the orbital binding energies and mixing coefficients are obtained from the corresponding energy and mixing-coefficient data, respectively. The normalization of channels 6 and 7 is performed independently within each \((J,\pi)\) block.}
	\label{tab:features}
	\begin{tabular}{@{}cll@{}}
		\toprule[0.8pt]
		Number & Symbol & Definition \\
		\midrule[0.5pt]
		1 & \(n_k\) & \(N_k/g_k\) \\
		2 & \(J_k\) & Subshell angular momentum \\
		3 & \(J_{\mathrm{cpl}}\) & Intermediate coupling \\
		  &    &  angular momentum \\
		4 & \({\varepsilon}_k\) & \(\log_{10}\varepsilon_k\), min--max normalized \\
		5 & \(e_k\) & \(|n_k-n_k^{\mathrm{ref}}|\) \\
		6 & \({\Delta E}\) & Normalized \(\mathrm{sgn}(\Delta E)\log_{10}(1+|\Delta E|)\), \\
		& & \(\Delta E=\sum_k\varepsilon_k(N_k-N_k^{\mathrm{ref}})\) in eV \\
		7 & \(\Delta N\) & \(\frac{1}{2}\sum_k|N_k-N_k^{\mathrm{ref}}|\), normalized \\
		\bottomrule[0.8pt]
	\end{tabular}
\end{table}

\subsection{Computational Workflow}

\begin{figure*}[htbp]
	\centering
	\includegraphics[width=1.0\textwidth]{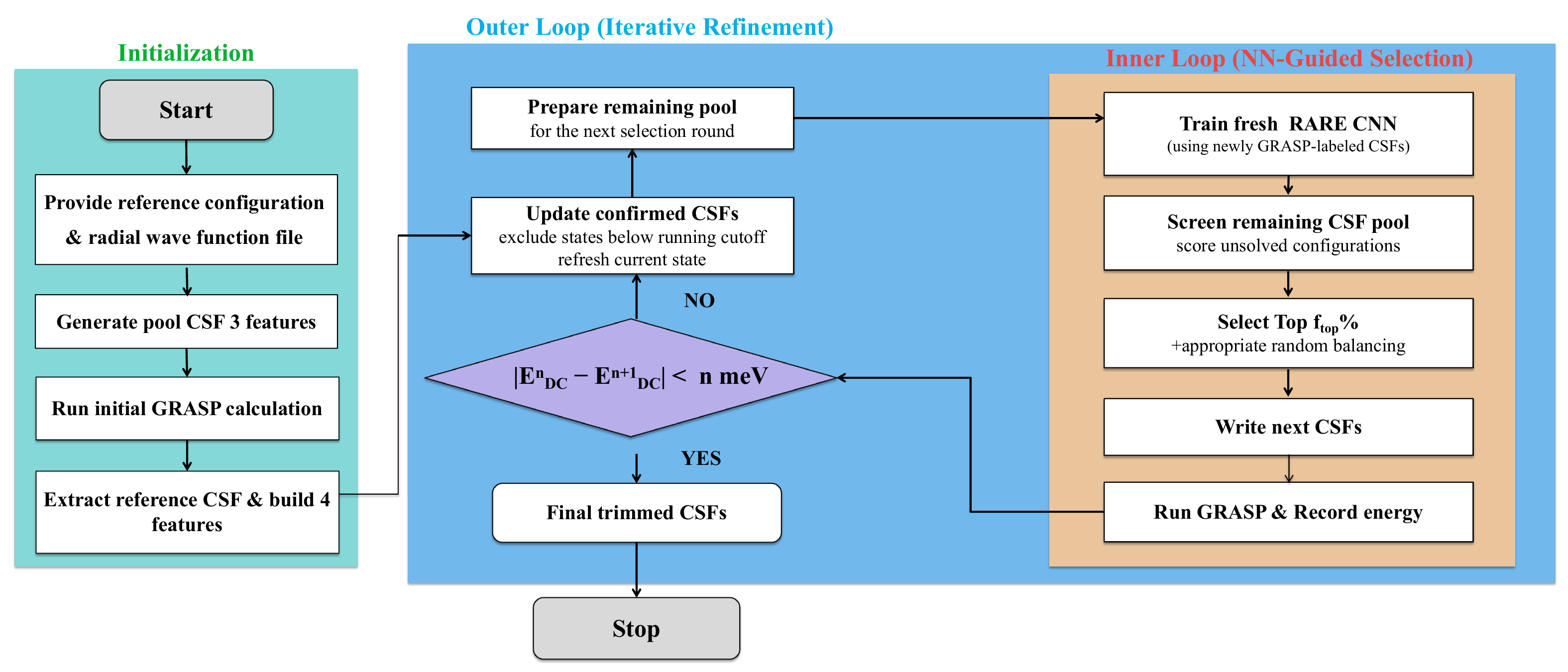}
	\caption{Schematic workflow of the RARE-assisted
		configuration-interaction calculations.
		The initialization stage generates the candidate CSF pool
		and constructs the seven input features, comprising three basic
		descriptors and four additional channels for RARE, obtained
		from an initial GRASP calculation.
		The outer loop updates the retained CI space according to
		a running cutoff and monitors the energy convergence.
		Within the inner loop, the RARE convolutional neural network
		is trained using the evaluated CSFs to rank the unexplored candidates,
		which are subsequently selected for the next GRASP calculation.
		Convergence is assessed using the uncorrected Dirac--Coulomb eigenenergies: the energy difference between two consecutive iterations, given in meV, serves as the convergence criterion. This threshold cannot be set universally, as it depends on the requirements of the specific atomic data and on the properties of the target atomic system.
	}
	
	\label{Fig 2}
\end{figure*}

The overall computational workflow of the proposed method is illustrated in Fig.~\ref{Fig 2}.

\subsubsection{Initialization Stage}

During initialization, suitable reference configurations are selected for the target atomic states, and the radial orbitals are optimized layer by layer within a restricted configuration space for subsequent large-scale CI calculations. The dominant CSFs associated with the reference configurations are loaded into the initial CSF pool, and the three basic input channels, \((n^*_k, j^*_k, J^*_{\mathrm{cpl}})\), used in the baseline CNN are generated. A user-defined fraction of the remaining non-primary CSFs is randomly sampled and combined with the primary CSFs to construct the initial CI subspace. For example, a sampling fraction of 1\% is used in the Re I benchmark.

The initial CI subspace is then diagonalized using the RCI procedure implemented in the GRASP2018 package, and the corresponding CI mixing coefficients are extracted. For each \((J,\pi)\) block, the CSF with the largest absolute mixing coefficient is identified as the reference CSF. The orbital-energy channel and the three reference-relative channels are subsequently constructed with respect to these reference CSFs. One reference CSF is selected for each \((J,\pi)\) block, and its identity remains fixed throughout the subsequent configuration-selection procedure.

\subsubsection{Outer Loop: Iterative Refinement}

At the beginning of each outer iteration, the energy convergence of each active block is checked against the predefined criterion. If the convergence criterion is satisfied, the corresponding block is considered converged. Once all blocks have converged, the final pruning procedure is performed and the calculation terminates. Otherwise, the set of retained CSFs is updated. CSFs with weights below the current dynamic truncation threshold are discarded, the status of the remaining CSFs is updated, and the unexplored candidates are assembled into a candidate pool.

Because the outer loop removes CSFs, the configuration spaces generated in successive iterations are not nested. Consequently, the variational monotonicity argument does not apply, and the calculated energies are not necessarily monotonic with respect to the iteration number. The updated candidate pool is then passed to the inner-loop neural-network-based selection procedure. After one round of selection in the inner loop, the newly selected CSFs are added to the CI space for the next RCI calculation. The updated CI space is subsequently evaluated in the next outer iteration, and the procedure is repeated until the convergence criterion is satisfied.

\subsubsection{Inner Loop: Neural-Network-Guided CSF Selection}

At each outer iteration, the currently selected CI space is diagonalized using the RCI procedure, yielding the expansion coefficient \(c_i\) for each included CSF. The squared modulus \(w_i=|c_i|^2\) is used as the importance metric to quantify the contribution of each CSF to the target atomic-state wave function.

Since the weights of different CSFs may span several orders of magnitude, a logarithmic truncation threshold \(\tau_t\) is introduced to classify the evaluated CSFs into important and unimportant categories. A CSF is assigned a positive label, \(y_i=1\), if \(\log_{10}w_i>\tau_t\), and a negative label, \(y_i=0\), otherwise. As the outer iterations proceed, the threshold is gradually lowered according to a predefined truncation strategy, allowing CSFs with progressively smaller weights to be included in the importance assessment. These binary labels are used to train the neural network, which then predicts the importance of candidate CSFs that have not yet been included in a CI diagonalization and guides the subsequent expansion of the configuration space \cite{Bilous2023PRL}.

At each iteration, a RARE-CNN classifier is initialized and trained from scratch using the updated labels. The trained classifier assigns importance scores to the unexplored candidate CSFs, which are then ranked accordingly. The highest-ranked candidates are selected and combined with an additional randomly sampled exploration set to construct the extended CI space for the next RCI diagonalization. Specifically, for each CSF selected by the classifier, \(N_{\mathrm{rand}}\) additional CSFs are randomly sampled from the candidates not selected by the classifier, where \(N_{\mathrm{rand}}\) is a user-defined parameter. These randomly selected CSFs are also evaluated in the subsequent RCI calculation and incorporated into the training dataset in the next iteration. This random exploration is intended to broaden the candidate-space sampling rather than to balance the numbers of important and unimportant CSFs. The training labels are determined exclusively by the threshold criterion \(\log_{10}w_i>\tau_t\), without oversampling, undersampling, or class weighting.

After the energy convergence criterion has been satisfied, a less stringent weight cutoff can be applied to the final CI expansion to further prune the many-electron wave function.

\section{Results and discussion} \label{sec:results}

\subsection{Ground-state energy of Re I}

To assess the effectiveness of the physical descriptors introduced in RARE, we perform benchmark calculations for the ground state of Re I using the SD*(3p, 9h) space, which contains 4,267,362 CSFs, and the full-space eigenenergy of $-454661.1637$~eV is adopted as the reference \cite{Bilous2023PRL}. The energy deviation is defined as $\Delta E=|E_{\mathrm{selected}}-E_{\mathrm{full}}|$.

Starting from the three basic descriptors of RARE, we introduce each of the four additional physical descriptors separately and compare the resulting models with the full seven-channel representation (RARE-7). The original three-channel CNN of Ref.~\cite{Bilous2023PRL} is included as an external benchmark. For the RARE variants, the initial sampling, the radial orbital basis, the network architecture, and the truncation schedule are kept identical, differing only in the input feature representation. Multiple independent trials are carried out. Within each trial, all RARE calculations share an identical random seed, while different trials use distinct seeds.

\begin{figure}[htbp]
	\centering
	\begin{minipage}{0.90\linewidth}
		\centering
		\includegraphics[width=\linewidth]{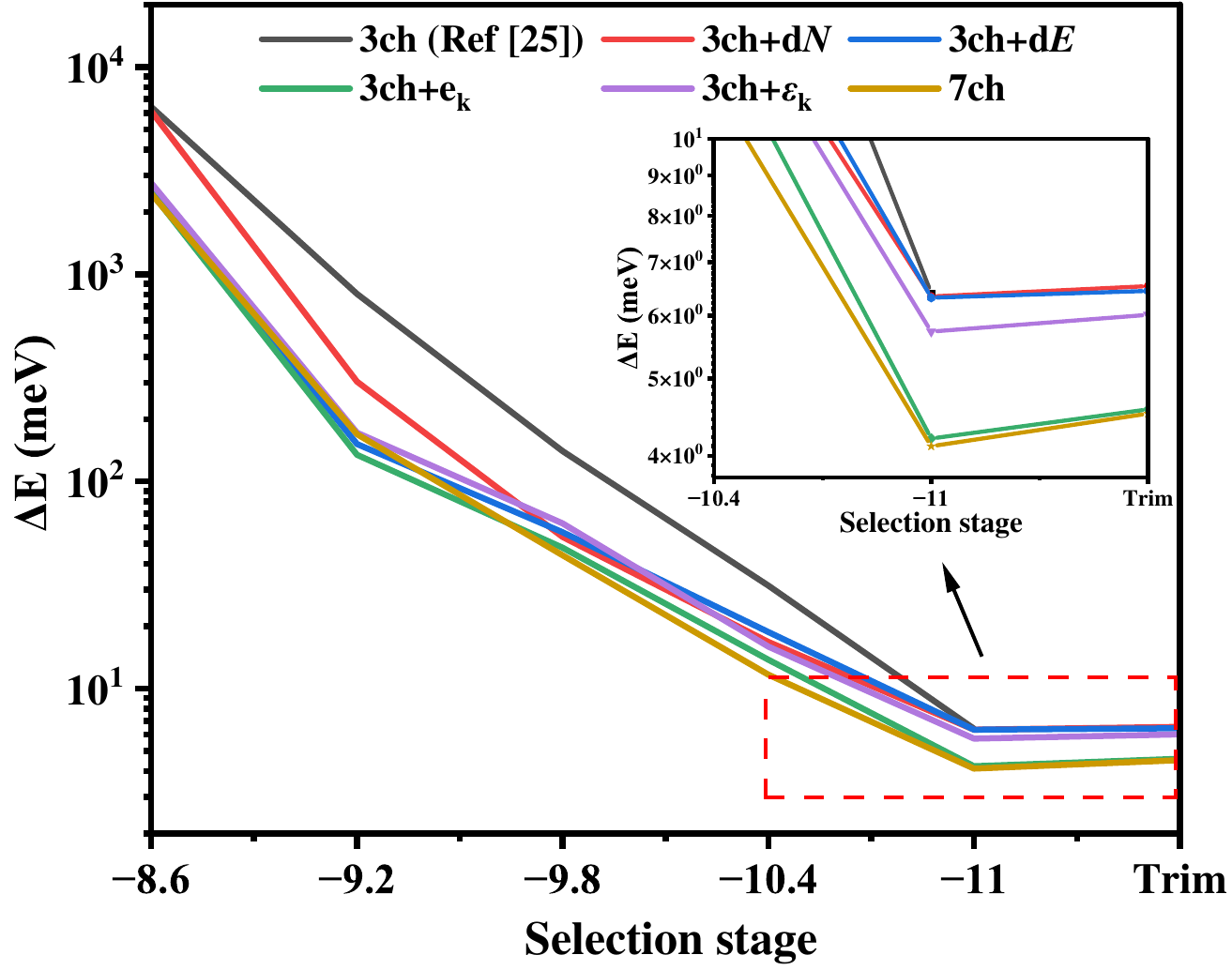}
	\end{minipage}
	\caption{Energy deviations of the Re I ground state relative
		to the full-CSF-space result at successive
		configuration-selection stages.
		The original three-channel CNN of Ref.~\cite{Bilous2023PRL}
		is compared with four RARE variants incorporating
		an individual additional physical descriptor and with the
		full seven-channel RARE model.
		The horizontal axis represents the successive
		truncation thresholds $\log_{10}(w_i)$, followed
		by the final pruning stage (Trim).
		The main panel uses a logarithmic energy scale,
		whereas the inset shows the final selection and
		pruning stages on a linear scale.
		All RARE variants use the same random seed and
		computational protocol, differing only in the input
		feature representation.}
	\label{fig tdxr}
\end{figure}

As shown in Fig.~\ref{fig tdxr}, the four individually augmented models exhibit different energy convergence behaviors. Among them, the model incorporating the reference-relative occupation-change descriptor ($e_k$) consistently yields the smallest energy deviation at each selection stage. At the final truncation threshold of $-11.0$, the energy deviations obtained with ($\Delta N$), ($\Delta E$), ($\varepsilon_k$), and ($e_k$) are 6.340, 6.316, 5.727, and 4.204~meV, respectively, whereas the full RARE-7 model yields a deviation of 4.111~meV.

\begin{table*}[htbp]
	\caption{Effect of final pruning on the CSF-space size 
		and energy deviations for the ground state of Re I 
		using different physical descriptors. 
		The CSF reduction ratio and the relative increase 
		in energy deviation are defined as 
		$R_{\rm CSF}=(N_{-11.0}-N_{\rm Final})/N_{-11.0}\times100\%$ 
		and 
		$R_E=(\Delta E_{\rm Final}-\Delta E_{-11.0})/
		\Delta E_{-11.0}\times100\%$, respectively. 
		All energy deviations are given in meV relative 
		to the full-CSF-space result.}
	\label{tab:pruning_csf_energy}
	\centering
	\setlength{\tabcolsep}{11.5pt}
	\begin{tabular}{@{}lcccccc@{}}
		\toprule[0.8pt]
		Model & $N_{\rm CSF}$ ($-11.0$) 
		& $N_{\rm CSF}$ (Final) 
		& Reduction (\%) 
		& $\Delta E$ ($-11.0$) 
		& $\Delta E$ (Final) 
		& Increase (\%) \\
		\midrule[0.5pt]
		RARE-3+${\varepsilon}_k$ 
		& 795,918 & 728,176 & 8.51 
		& 5.727 & 6.012 & 4.98 \\
		RARE-3+$e_k$ 
		& 818,748 & 739,460 & 9.68 
		& 4.204 & 4.573 & 8.78 \\
		RARE-3+$\Delta N$ 
		& 803,874 & 733,975 & 8.70 
		& 6.340 & 6.532 & 3.03 \\
		RARE-3+$\Delta E$ 
		& 798,601 & 731,827 & 8.36 
		& 6.316 & 6.442 & 1.99 \\
		RARE-7 
		& 809,967 & 729,794 & 9.90 
		& 4.111 & 4.517 & 9.88 \\
		\bottomrule[0.8pt]
	\end{tabular}
\end{table*}

Table \ref{tab:pruning_csf_energy} summarizes the corresponding CSF-space sizes and energy deviations before and after final pruning. The final selection stage retains approximately $8\times10^5$ CSFs for all RARE variants. Subsequent pruning removes an additional 8.36\%--9.90\% of the retained CSFs, while increasing the energy deviations by only 0.13--0.41~meV. In particular, the ($e_k$)-augmented model and RARE-7 yield final energy deviations of 4.573 and 4.517~meV, respectively. RARE-7 retains 729,794 CSFs, corresponding to 17.1\% of the complete configuration space. Although the ($e_k$)-augmented model already approaches the energy accuracy of the full model, the seven-channel representation provides a more comprehensive description of the physical properties of the candidate CSFs. We therefore adopt the full representation in the subsequent calculations. Compared with the ($e_k$)-augmented model, RARE-7 achieves a slightly smaller energy deviation while using 9,666 fewer CSFs after final pruning. This result indicates a favorable balance between energy accuracy and CI-space size for the full representation in the present benchmark. To further assess the robustness of the complete RARE framework, we carry out 10 independent trials with different random initializations and no fixed random seeds, and compare the resulting energy deviations with those obtained using the CNN approach of Ref.~\cite{Bilous2023PRL}.

\begin{figure}[htbp]
	\centering
	\begin{minipage}{1.00\linewidth}
		\centering
		\includegraphics[width=\linewidth]{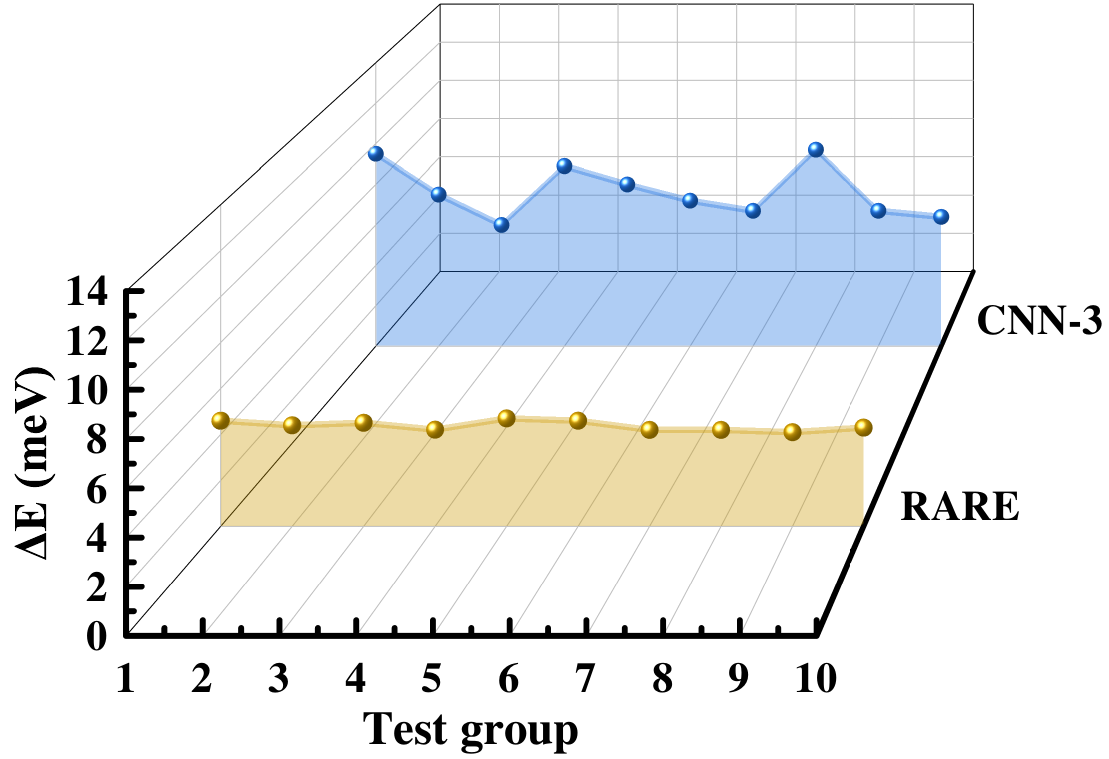}
	\end{minipage}
	\caption{Energy deviations of the Re I ground state relative to the full-CSF-space result, obtained at the final iteration using CNN-3 and RARE. The horizontal axis denotes the trial index, and the vertical axis represents the energy deviation.}
	\label{fig wen ding}
\end{figure}

As shown in Fig.~\ref{fig wen ding}, CNN-3 exhibits relatively large fluctuations in the energy deviation across the independent trials, whereas the RARE results show a more concentrated distribution. Although both methods can obtain energies reasonably close to the reference values from the full configuration space, RARE demonstrates better reproducibility under different random initializations. This indicates that the added reference-state-related features not only improve the energy prediction accuracy but also reduce the sensitivity of the final results to the stochastic elements of the calculation.

\begin{table}[htb]
	\centering
	\small
	\setlength{\tabcolsep}{16pt}
    \caption{Statistical results from ten independent trials. Energies are deviations from the full-CSF-space reference and are given in meV. Mean and SD denote the mean value and the standard deviation, respectively, of these energy deviations over the ten independent trials. The variance ratio is $\mathrm{var}(\mathrm{CNN\text{-}3})/\mathrm{var}(\mathrm{RARE})$. }

	\label{tab:fancha}
	\begin{tabular}{@{}lccc@{}}
		\toprule[0.8pt]
		Model & Mean & SD & Variance ratio \\
		\midrule[0.5pt]
		RARE   & 4.382 & 0.209 & 1 \\
		CNN-3  & 7.660 & 1.318 & 39.56 \\
		\bottomrule[0.8pt]
	\end{tabular}
\end{table}

As shown in Table \ref{tab:fancha}, RARE achieves a mean energy deviation of 4.382~meV with a standard deviation of 0.209~meV, while the corresponding values for CNN-3 are 7.660~meV and 1.318~meV, respectively. The standard deviation of RARE is reduced by approximately 84.1\%, corresponding to a variance ratio of 39.56. The Brown--Forsythe test yields $p=0.00213$ \cite{Brown1974}, indicating a statistically significant difference in the variance between the two methods. Furthermore, the two-sided Welch's $t$-test gives $p=2.11\times10^{-5}$ \cite{WELCH1947}, demonstrating a statistically significant difference in their mean energy deviations. These results indicate that RARE improves not only the average energy accuracy but also the reproducibility of the calculations under different random initializations.

	\begin{figure}[htbp]
	\centering
	\begin{minipage}{0.90\linewidth}
		\centering
		\includegraphics[width=\linewidth]{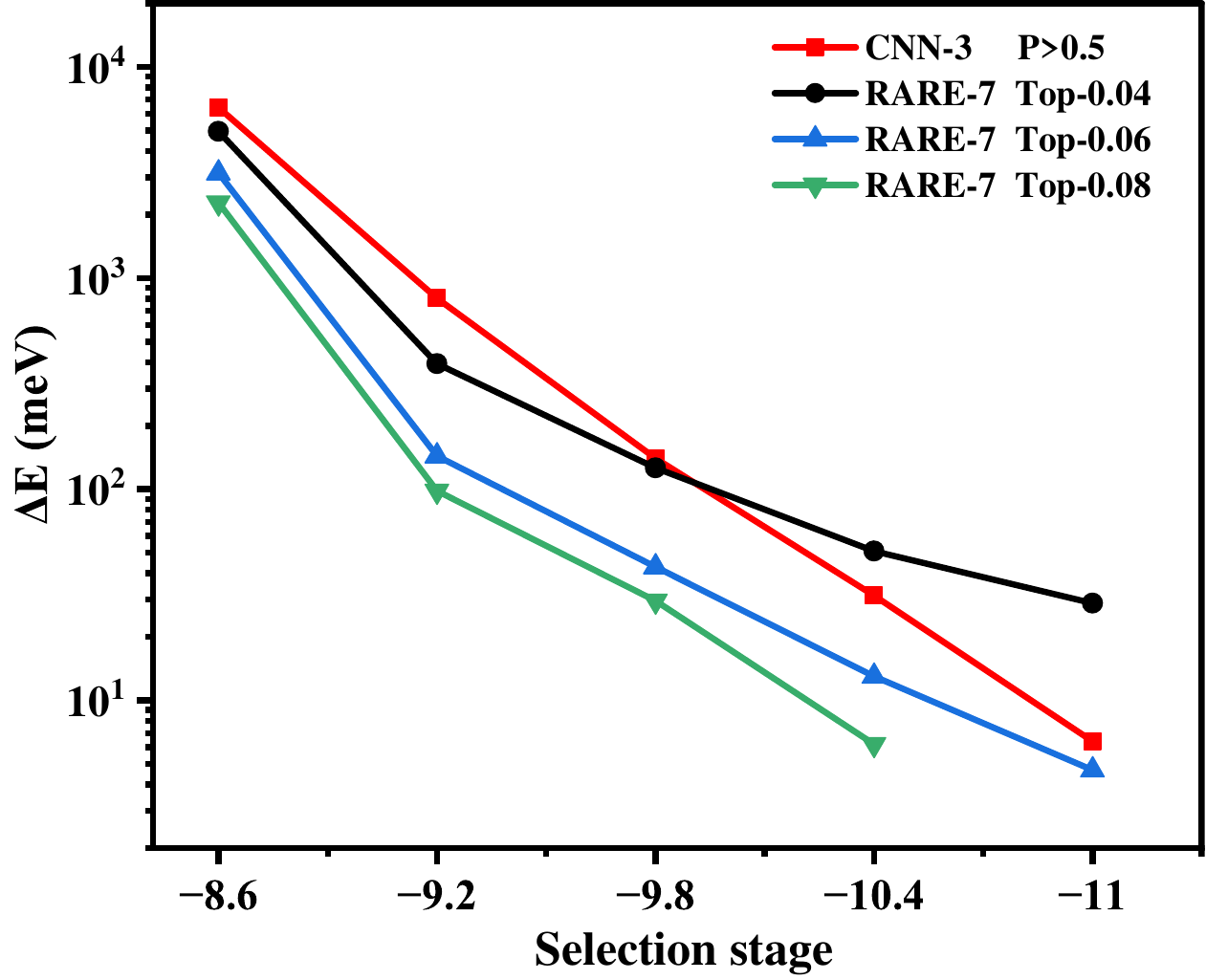}
	\end{minipage}
	\caption{Ground-state energy deviations of Re I obtained using CNN-3 and RARE with different selection fractions. The truncation cutoffs for five iterations are benchmarked against the full-space reference. The classifier output $P\in[0,1]$ denotes the predicted probability that a candidate CSF belongs to the important class. The CNN-3 baseline retains CSFs with $P>0.5$, following Ref.~\cite{Bilous2023PRL}, whereas RARE ranks the candidates and selects a fixed top fraction.}
	\label{fig top}
\end{figure}

To investigate the effect of the top-selection fraction on the energy accuracy, we perform systematic comparisons using three representative values ($\mathrm{Top} = 0.04$, $0.06$, and $0.08$), with the original CNN-3 method serving as the benchmark. All calculations follow the same five predefined truncation thresholds ($-8.6$, $-9.2$, $-9.8$, $-10.4$, and $-11.0$) and use the same random-seed setting. As shown in Fig.~\ref{fig top}, the energy deviation generally decreases with increasing top-selection fraction at the corresponding selection stages. In particular, $\mathrm{Top} = 0.04$ does not reach the 10~meV criterion \cite{Bilous2023PRL} even at the final stage, whereas $\mathrm{Top} = 0.06$ exhibits a final energy deviation comparable to that of CNN-3. The $\mathrm{Top} = 0.08$ scheme yields the smallest energy deviation among the three tested fractions at the stages where all three schemes are compared.

A larger top-selection fraction retains more high-ranked CSFs during intermediate iterations and may consequently require a larger intermediate CI space and additional computational effort. However, an increase in the intermediate CSF count does not necessarily translate into a larger final retained space, as subsequent iterative truncation and final pruning modify the configuration space. As demonstrated by the CSF-count comparisons presented above, the final number of retained CSFs is not necessarily proportional to the intermediate expansion. These results illustrate the influence of the top-selection fraction on the energy accuracy, while highlighting the associated trade-off between the energy deviation and the intermediate computational requirements.

\subsection{Energy-level calculations for Pr$^{9+}$}

To test RARE on a highly charged ion, we perform comparative calculations of the energy levels of the complex-shell $\mathrm{Pr}^{9+}$ ion using both the CNN-3 model and RARE. $\mathrm{Pr}^{9+}$ is a candidate system for next-generation ionic optical clocks \cite{Bekker2019}; accurate level energies are required for determining its transition frequency, frequency-shift corrections, and polarizability.

\begin{table*}[htbp]
\caption{
	Direct joint $J=0,1$ benchmark for Pr$^{9+}$
	using a shared RARE classifier.
	$\Delta E_{\mathrm{DC}}$ and
	$\Delta E_{\mathrm{exc}}$ are deviations
	from the complete SDT-RCI results.
	$E_{\mathrm{DC}}$ is used for convergence
	assessment, $E_{\mathrm{tot}}$ and
	$E_{\mathrm{exc}}$ include Breit and QED
	corrections.
	$\mathrm{Diff} =
	|E_{\mathrm{exc}}-E_{\mathrm{expt}}|
	/E_{\mathrm{expt}}\times100\%$,
	where $E_{\mathrm{expt}} =
	28561.06~\mathrm{cm}^{-1}$. \cite{Bekker2019}
	For compactness, $E_{\mathrm{DC}}+9218$
	and $E_{\mathrm{tot}}+9205$
	are tabulated in Hartree.
}
	\label{tab2:j=0,1}
	\centering
	\small
	\setlength{\tabcolsep}{4.5pt}
	
	\begin{tabular}{@{}lrrrr@{}}
		\toprule[0.8pt]
		\multicolumn{5}{c}{(a) \(^3P_0\) (\(J=0\))} \\
		\cmidrule(lr){1-5}
		Space &
		\(N_{\mathrm{CSF}}\) &
		\(E_{\mathrm{DC}}+9218\) &
		\(\Delta E_{\mathrm{DC}}\) &
		\(E_{\mathrm{tot}}+9205\) \\
		& & (Ha) & (meV) & (Ha) \\
		\midrule[0.5pt]
		SDT-RCI         & 109{,}979 & $-0.3234325$ & $0$     & $-0.3467873$ \\
		RARE (1st iter) & 26{,}615  & $-0.3234262$ & $+0.17$ & $-0.3467809$ \\
		RARE (2nd iter) & 31{,}438  & $-0.3234314$ & $+0.03$ & $-0.3467863$ \\
		RARE (3rd iter) & 37{,}234  & $-0.3234321$ & $+0.01$ & $-0.3467869$ \\
		Final pruned    & 14{,}815  & $-0.3234313$ & $+0.03$ & $-0.3467861$ \\
		\bottomrule[0.8pt]
	\end{tabular}
	
	\vspace{5pt}
	
	\begin{tabular}{@{}lrrrrrrr@{}}
		\toprule[0.8pt]
		\multicolumn{8}{c}{(b) \(^3P_1\) (\(J=1\))} \\
		\cmidrule(lr){1-8}
		Space &
		\(N_{\mathrm{CSF}}\) &
		\(E_{\mathrm{DC}}+9218\) &
		\(\Delta E_{\mathrm{DC}}\) &
		\(E_{\mathrm{tot}}+9205\) &
		\(E_{\mathrm{exc}}\) &
		\(\Delta E_{\mathrm{exc}}\) &
		Diff \\
		& & (Ha) & (meV) & (Ha) &
		(cm\(^{-1}\)) & (cm\(^{-1}\)) & (\%) \\
		\midrule[0.5pt]
		SDT-RCI         & 314{,}253 & $-0.1905569$ & $0$     &
		$-0.2158704$ & 28{,}732.95 & $0$     & 0.602 \\
		RARE (1st iter) & 70{,}502  & $-0.1905476$ & $+0.25$ &
		$-0.2158610$ & 28{,}733.60 & $+0.65$ & 0.604 \\
		RARE (2nd iter) & 91{,}207  & $-0.1905554$ & $+0.04$ &
		$-0.2158689$ & 28{,}733.05 & $+0.10$ & 0.602 \\
		RARE (3rd iter) & 108{,}908 & $-0.1905564$ & $+0.01$ &
		$-0.2158699$ & 28{,}732.96 & $+0.01$ & 0.602 \\
		Final pruned    & 44{,}154  & $-0.1905557$ & $+0.03$ &
		$-0.2158692$ & 28{,}732.95 & $0.00$  & 0.602 \\
		\bottomrule[0.8pt]
	\end{tabular}
\end{table*}

\begin{table*}[htbp]
	\caption{Energy levels of the $\mathrm{Pr}^{9+}$ ion obtained via different computational methods, with all energies given in units of $\mathrm{cm}^{-1}$. The relative deviation is defined as $\mathrm{Diff}=|\text{Final}-\text{Expt}|/\text{Expt}\times100\%$. }
	\label{tab3:j=234}
	\centering
	\setlength{\tabcolsep}{11.5pt}
	\begin{tabular}{@{}cccccccc@{}}
		\toprule[0.8pt]
		Ion	& Config & Ref. \cite{Zhang2025} & CI+all-order \cite{Safronova2014} & CNN-3 & This work &  Expt. \cite{Bekker2019} & Diff(\%) \\
		\midrule[0.5pt]
		$\mathrm{Pr}^{9+}$
		&   $5s^2 5p^2 \,[^3P_0]$ & 0 & 0 & 0 & 0 & 0 & 0  \\
		& $5s^2 5p 4f \,[^3G_3]$ & 22,195 & 21,055 & 22,205 & 22,269 & 22,101 & 0.76       \\
		& $5s^2 5p 4f \,[^3F_2]$ & 24,382 & 23,845 & 23,921  & 24,274  & 24,494 & 0.90        \\
		& $5s^2 5p 4f \,[^3F_3]$ & 26,720 & 26,182 & 27,021 & 27,106 & 27,287  & 0.66      \\
		& $5s^2 5p 4f \,[^3G_4]$ & 28,940 & 28,474 & 28,819  & 29,064  & 29,231 & 0.57 \\        
		\bottomrule[0.8pt]
	\end{tabular}
\end{table*}

In the present work, the self-consistent-field (SCF) calculations are initiated within the Dirac--Hartree--Fock (DHF) approximation. At the SCF stage, all occupied orbitals are optimized to yield spectroscopic orbitals, which are subsequently held fixed throughout the correlation calculations. Only single and double excitations are employed to incorporate the valence--valence (VV) and valence--core (CV) correlation effects arising from excitations of the $4f$, $5s$, and $5p$ valence orbitals to virtual correlation orbitals. This strategy accelerates the SCF orbital optimization procedure and yields complete radial wave functions for all orbitals. To verify the numerical convergence of the computational results, the virtual orbital basis is systematically expanded and optimized up to a maximum principal quantum number $n_\mathrm{max}=10$ and a maximum angular quantum number $l_\mathrm{max}=5$. Following the orbital optimization and convergence validation, the configuration space is further extended by including single, double, and triple (SDT) excitations for the subsequent iterative calculations.

To evaluate the accuracy of RARE directly in a multi-block setting, we perform a benchmark calculation in which the $J=0$ and $J=1$ states of $\mathrm{Pr}^{9+}$ are treated jointly using a shared classifier. Since the complete SDT-RCI calculations are computationally feasible for all blocks, the unselected Dirac--Coulomb eigenenergies serve as direct reference values. 

As shown in Table~\ref{tab2:j=0,1}, RARE achieves the prescribed accuracy of $0.5\ \mathrm{meV}$ after only the first neural-network-guided expansion, with eigenenergy deviations of $0.17$ and $0.25\ \mathrm{meV}$ for the $J=0$ and $J=1$ blocks, respectively. Further iterations are included to examine the numerical refinement and the stability of the final pruning. The Breit and QED-corrected total and excitation energies are additionally reported at each stage for completeness and comparison, but are not involved in the convergence assessment.

The deviations for the $J=0$ and $J=1$ blocks decrease to $0.03$ and $0.04\ \mathrm{meV}$ at the second expansion, and to $0.01\ \mathrm{meV}$ at the third expansion. The energy changes between successive expansions are $0.14$ and $0.21\ \mathrm{meV}$ from the first to the second, and $0.02$ and $0.03\ \mathrm{meV}$ from the second to the third, all satisfying the preset internal tolerance of $0.05\ \mathrm{meV}$. This indicates numerical convergence after two refinement steps.

The transition energy $E(^3P_1)-E(^3P_0)=28\,732.95\ \mathrm{cm^{-1}}$ changes by $+0.65$, $+0.10$, and $+0.01\ \mathrm{cm^{-1}}$ at the first, second, and third expansions, respectively.
Final trimming retains 14,815 and 44,154 CSFs (13.5\% and 14.1\% of the SDT spaces), leaves both eigenenergies within $0.03\ \mathrm{meV}$ of the unselected values, and leaves the transition energy unchanged to within $0.01\ \mathrm{cm^{-1}}$.

Table~\ref{tab3:j=234} evaluates the overall physical model---including the basis, SDT truncation, Breit/QED corrections, and orbital optimization---and does not isolate the selection error alone. The selection error is quantified separately in Table~\ref{tab2:j=0,1}, where the reference is the complete SDT-RCI space computed with the same orbitals.

All calculations were performed using GRASP2018 with 8 MPI processes. For the conventional SDT-RCI calculation without RARE selection (424,232 CSFs), the reported computational time of 8.5~h and the storage requirement of 156~GB account for the diagonalization stage only. The three RARE expansion stages (146,142 CSFs in total) required 1.5~h and 14~GB, including the neural-network training. Subsequent final trimming reduced the CSF space to 58,969 CSFs and the temporary storage requirement to 5.9~GB. Feature construction, initial candidate-pool generation, and orbital optimization are excluded from both the computational-time and storage estimates. The reported storage values refer to the temporary files in \texttt{tmp\_mpi/}, rather than to persistent wavefunction files. The resulting reduction ratio is specific to the atomic system and the computational implementation.

To further examine the applicability of RARE to multi-level calculations of complex highly charged ions, we perform relativistic atomic structure calculations for the ground state and several low-lying excited states of $\mathrm{Pr}^{9+}$. Given that the ground and excited states possess distinct dominant electronic configurations, their radial orbitals are optimized independently, and SDT-RCI spaces are constructed on the corresponding fixed orbital basis sets. The ground state uses an independent single-block configuration selection procedure, while the excited states are treated with neural-network-assisted configuration selection within a unified multi-block framework. The Breit interaction and QED corrections are further incorporated in the finally selected CI space to obtain the final energy level structure.

For a consistent comparison of the excitation energies, the unselected SDT-RCI result for the $J=0$ ground state is adopted as the energy reference. As discussed above, the applicability of the RARE algorithm to $J=0$ configuration selection is examined separately via direct comparison with the corresponding unselected calculation. Table \ref{tab3:j=234} presents the transition energies of $\mathrm{Pr}^{9+}$ calculated in this work, together with comparisons to the experimental measurements and previous theoretical results. The relative deviations of the four target energy levels from the experimental values range from 0.57\% to 0.90\%, indicating that the adopted computational scheme reproduces the energy level structure of these excited states reliably.

Among the four levels considered, the RARE excitation energies show consistently good agreement with experiment, with relative deviations ranging from 0.57\% to 0.90\%. This represents a narrower deviation range than those obtained in Ref.~\cite{Zhang2025} (0.43\%--2.08\%) and with the CI+all-order method \cite{Safronova2014} (2.59\%--4.73\%), demonstrating the high accuracy and consistency of RARE across the different levels. Although Ref.~\cite{Zhang2025} yields closer agreement with experiment for the \(^3G_3\) and \(^3F_2\) levels, RARE achieves a more uniform accuracy across the four levels. Furthermore, compared with CNN-3, RARE improves the accuracy of the ${}^3F_2$, ${}^3F_3$, and ${}^3G_4$ energy levels under identical computational conditions, including the same radial orbitals, initial sampling, and iterative strategy. Specifically, the corresponding relative deviations decrease from 2.34\%, 0.98\%, and 1.41\% to 0.90\%, 0.66\%, and 0.57\%, respectively.

For the million-CSF spaces, convergence is assessed from the energy change between successive iterations. The \(J=0,1\) benchmark provides the quantitative calibration of the selection error, and the \(J=2,3,4\) results demonstrate the space compression and the iterative stability.

\begin{table}[htbp]
	\caption{
		CSF-space reduction for Pr$^{9+}$.
		\(\Delta E_{\mathrm{DC}}^{\mathrm{last}}\) denotes the absolute
		Dirac--Coulomb eigenenergy change between the last two selection
		iterations, and \(\Delta E_{\mathrm{DC}}^{\mathrm{trim}}\) the change after final pruning. Final denotes the space after pruning.
	}
	\label{tab4:csf:csf}
	\centering
	\small
	\setlength{\tabcolsep}{7pt}
	\begin{tabular}{@{}crrrrr@{}}
		\toprule[0.8pt]
		$J$ & SDT-RCI & RARE & Final &
		\shortstack{$\Delta E_{\mathrm{DC}}^{\mathrm{last}}$\\ (meV)} &
		\shortstack{$\Delta E_{\mathrm{DC}}^{\mathrm{trim}}$\\ (meV)} \\
		\midrule[0.5pt]
		0 & 109,979   & 35,122  & 12,893  & 0.02 & 0.01 \\
		2 & 1,080,685 & 185,230 & 102,876 & 0.01 & 0.01 \\
		3 & 1,329,440 & 232,807 & 133,722 & 0.01 & 0.02 \\
		4 & 1,438,208 & 260,482 & 142,050 & 0.01 & 0.01 \\
		\bottomrule[0.8pt]
	\end{tabular}
\end{table}

To examine the reduction of the CI expansion space, Table \ref{tab4:csf:csf} summarizes the numbers of CSFs retained at different stages of the Pr$^{9+}$ calculations and the associated Dirac--Coulomb energy changes. For the $J=2,3,4$ excited states, the complete CSF spaces generated by SDT excitations contain 1,080,685, 1,329,440, and 1,438,208 CSFs, respectively. The CI spaces selected by RARE contain 185,230, 232,807, and 260,482 CSFs, corresponding to approximately 17\%--18\% of the original spaces. After energy convergence is reached, a final cutoff on the CI coefficients is applied to remove configurations with small contributions. The resulting expansions contain 102,876, 133,722, and 142,050 CSFs, respectively, corresponding to approximately 10\% of the original SDT spaces. Subsequent CI calculations show only small changes in the target energies following this final reduction; after final pruning, the Dirac--Coulomb eigenenergies change by 0.01--0.02~meV for \(J=0,2,3,4\).

For the $J=0$ ground state, the complete SDT space contains 109,979 CSFs.
The numbers are reduced to 35,122 after RARE selection and to 12,893 after final pruning, retaining approximately 11.7\% of the original space.
This calculation also demonstrates that the present configuration-selection procedure can be applied to zero-angular-momentum states. The $J=0$ results in Table \ref{tab4:csf:csf} correspond to an independent single-block production calculation, whereas Table \ref{tab2:j=0,1} presents a separate joint $J=0,1$ benchmark using a common fixed radial orbital basis. Therefore, the final CSF counts from these two calculations are not directly comparable.

Direct diagonalization of the complete SDT spaces
for the $J=2,3,4$ excited states was beyond the
computational resources available in this work.
Therefore, for these energy levels of $\mathrm{Pr}^{9+}$, we iteratively expand the CI space via RARE. Convergence is assessed from \(\Delta E_{\mathrm{DC}}<0.05\)~meV between
successive iterations and from the shift after final pruning.  This establishes
numerical stability, not an absolute error bound; the direct \(J=0,1\)
benchmark provides the quantitative calibration, and the \(J=2,3,4\) results show
the space compression and the iterative stability.

\section{Conclusion and Outlook} \label{sec:conclusion}

We have developed RARE, a reference-anchored neural-network
framework for efficient configuration selection in large-scale
relativistic CI calculations. It extends neural-network-assisted
selection to multiple $J$ blocks of the same parity, including
$J=0$. Individual-descriptor benchmarks for Re I highlight
the effectiveness of the orbital-resolved occupation-change
descriptor in CSF selection. Re I benchmarks further
demonstrate improved run-to-run reproducibility, with the standard
deviation and the mean of the energy deviations reduced by approximately 84\% and 43\%, respectively. For Pr$^{9+}$,
direct joint benchmarks for $J=0,1$ show eigenenergy
deviations below 0.5~meV relative to the complete SDT-RCI
results after the first expansion. For the million-CSF
$J=2,3,4$ spaces, approximately 90\% of the CSFs are
eliminated after final pruning, with the Dirac--Coulomb eigenenergies
changing by only 0.01--0.02~meV between successive iterations. These results demonstrate the potential of RARE for reducing the computational cost of large-scale relativistic CI calculations. Future work will extend the framework to blocks of different parity and
investigate its applicability to a broader range of complex atomic systems.

\begin{acknowledgments}
	This work was supported by the National Natural Science Foundation of China (Grant No. 12674320), the National Key Research and Development Program of China (Grant No. 2022YFA1602500), and IAEA Coordinated Research Project (Grant No. F43028).
\end{acknowledgments}

\appendix


\bibliography{131}

\end{document}